%% file: samplepaper.tex
\documentclass[runningheads]{llncs}
\usepackage[T1]{fontenc}

\usepackage{graphicx}

\usepackage{graphicx}
\usepackage{amsmath}
\usepackage{amssymb}
\usepackage{mathtools}

\usepackage{algorithm}
\usepackage{algpseudocode}

\usepackage{todonotes}

\DeclareMathOperator{\esssup}{ess\ sup}

\begin{document}

\include{macros}

\title{Flow-based Slice Sampling}

\author{Anne Gierich\inst{1} \and
Paul Hagemann\inst{2}\orcidID{0009-0006-9679-5654} \and
Bj\"orn Sprungk\inst{1}\orcidID{0000-0001-8359-6863}}

\authorrunning{A. Gierich et al.}

\institute{Faculty of Mathematics and Computer Science, TU Bergakademie Freiberg, Freiberg, Germany\\\email{Anne.Gierich@math.tu-freiberg.de},\ \email{Bjoern.sprungk@math.tu-freiberg.de} \and
Bundesanstalt f\"ur Materialforschung und- pr\"ufung Berlin, Berlin, Germany
\email{paul.hagemann@bam.de}\\
}

\maketitle

\begin{abstract}
We consider slice sampling for approximate sampling from probability distributions that are known only up to a normalizing constant, as they occur, for instance, in Bayesian inference. 
In slice sampling we need to draw (again approximately) from restrictions of a reference or prior distribution to superlevel sets of the density or likelihood.
This is a computational bottleneck of the method.
We propose and analyze \emph{flow-based slice sampling} (FB-SS) where conditional flow matching, a promising method in generative learning, is used to learn and sample from the family of slice distributions.
Once trained, the resulting sampler requires only a single likelihood evaluation per transition --- in sharp contrast to many hybrid slice sampling algorithms.
We study and bound the effect of the bias introduced by the flow matching approximation of the slice distributions on the invariant measure of FB-SS using a perturbation result for Markov chains.
Furthermore, we consider an adjusted variant of FB-SS based on a Metropolis--Hastings correction that restores invariance with respect to the target distribution and illustrate the performance of the novel algorithms compared to common hybrid slice samplers in numerical experiments.

\keywords{Slice sampling \and flow matching \and Markov chain Monte Carlo
\and Bayesian inverse problems \and Generative modeling}
\end{abstract}

\section{Introduction}
\label{sec:introduction}

Sampling from probability distributions that are known only up to a normalizing constant is a fundamental problem arising in a wide range of applications, including Bayesian inference and inverse problems \cite{stuart_inverse_2010,dashti_bayesian_2017}, statistical physics, and molecular simulation; see, e.g.,~\cite{albergo2019flow,noe2019boltzmann}.
In these applications, the corresponding target distribution on $\bbR^d, d\in\bbN$, denoted throughout by $\post$, is of the form
\begin{equation}
    \post(\di x)
    =
    \frac{1}{Z}\,\likeli(x)\,\prior(\di x),
    \qquad
    Z
    =
    \int_{\bbR^d} \likeli(x)\,\prior(\di x),
    \label{eq:target_distribution}
\end{equation}
where $\prior$ 
denotes a reference probability measure and $\likeli\colon\bbR^d\to(0,\infty)$ is assumed to be measurable and such that $0<Z<\infty$.
In the Bayesian setting, $\prior$ corresponds to the prior distribution, $\likeli$ to the likelihood, and $\post$ to the posterior distribution.

Since $\pi$ can be a nonstandard and complex distribution, and since the normalizing constant $Z$ is typically unknown, a direct simulation of $\pi$ is not feasible.
The common ``workhorses" for simulation are Markov chain Monte Carlo (MCMC) methods, which generate Markov chains with $\pi$ as their invariant distribution.
Besides the well-known Metropolis--Hastings (MH) algorithm, another large class of MCMC algorithms is based on slice sampling~\cite{neal_slice_2000}. 
Here, an auxiliary slice variable is introduced and (approximate) sampling from the restriction
\[
    \slice(A)=\frac{\prior(A\cap S_u)}{\prior(S_u)},
    \qquad
    S_u:=\{x\in\bbR^d\colon \likeli(x)>u\},
\]
of the reference measure $\prior$ to superlevel sets $S_u$ of $\likeli$ is required. 
Exact sampling from these slice distributions is, however, generally not feasible. 
Practical slice sampling methods therefore employ approximate procedures, usually again in the form of on-the-slice Markov chain transition kernels that target the slice distributions --- known as \emph{hybrid slice sampling}.
The transition mechanism on the slice typically involves a stepping-out-and-shrinkage procedure \cite{neal_slice_2000} on (randomly chosen) lines or curves which is part of many common hybrid slice samplers such as \emph{elliptical slice sampling} \cite{murray_elliptical_2010} for Gaussian $\prior$ or Gibbsian polar slice sampling \cite{RudolfSchaer} for heavy-tailed $\prior$. 
These procedures may require multiple evaluations of $\likeli$ within a single transition of the Markov chain and can therefore become expensive when the likelihood is costly to evaluate.

In this work, we study a different approach to hybrid slice sampling.
Instead of constructing (costly) on-slice Markov kernels that target the slice distributions, we examine whether one can leverage the impressive progress in generative learning in recent years and learn a (conditional) generator for the slice distributions $\slice$. 
Mathematically, this means learning a conditional transport map $T_u\colon \bbR^d\to\bbR^d$ such that for any relevant level $u$ the pushforward of, say, the prior under $T_u$, satisfies $(T_u)_\# \prior = \slice$.
This would allow us to utilize the advantage of amortized inference \cite{cranmer2020} as opposed to the computationally more demanding on-slice MCMC methods, since, once the transport map is trained, the transition cost for transport-based slice sampling is negligible.
For learning such a conditional transport map, we propose conditional or Bayesian flow matching~\cite{lipman_flow_2023,chemseddine_conditional_2025,wald_flow_2025} due to its flexibility and relatively cheap training.
Using the learned transport map yields a \emph{flow-based slice sampler} (FB-SS). 
To generate joint data $(x,u)$ for training the conditional transport map, we characterize a joint distribution whose conditional distributions are precisely the slice distributions and propose a self-normalized importance sampling reformulation of the classical flow matching loss.
Moreover, we study and bound the bias introduced by the flow matching approximation of the slice distributions $(T_u)_\# \prior \approx \slice$.
To correct for this bias, one can exploit a classical and simple Metropolization correction, 
which turns the flow into the proposal of an independence MH kernel on each slice and yields the \emph{adjusted flow-based slice sampler} (AFB-SS). 
In this work, we study both novel approaches in numerical experiments and, particularly, compare them to existing transport-based approaches to slice sampling, namely, \emph{transport elliptical slice sampling} \cite{cabezas_transport_2023}.
This work differs from our ansatz in that the authors use a normalizing flow in order to turn (or transport) the complicated target $\post$ approximately into a standard normal distribution in $\bbR^d$, in which elliptical slice sampling is then performed.
Besides that, we also want to mention that normalizing flows have already been combined with MCMC, namely, independent Metropolis--Hastings, in the literature, see, e.g., \cite{Grenioux_2023}. 
Our work contributes to the existing body of work by studying normalizing flows for slice sampling, namely, the slice distributions.

\paragraph{Outline.} 
In Section \ref{sec:slice_sampling}, we recall slice sampling and outline the framework of transport-based slice sampling. 
Section \ref{sec:flow_matching} explains the conditional or Bayesian flow matching. 
In Section\ref{sec:FB_SS}, we introduce the FB-SS method, including its training and an analysis of its bias.
Moreover, in Section \ref{sec:AFB-SS} we propose the adjusted variant AFB-SS and study the performance of FB-SS and AFB-SS at two numerical examples in Section \ref{sec:numerics}. Finally, Section \ref{sec:conclusion} concludes.

\paragraph{Notation and standing assumptions.}
We consider $\bbR^d$ equipped with its Borel $\sigma$-algebra $\Bor(\bbR^d)$ and denote the set of probability measures on $\Bor(\bbR^d)$ with finite absolute $q$th moment by $\mc P_q(\bbR^d)$, $q\in\mathbb N$. 
To quantify the difference between $\mu_1,\mu_2 \in \mc P_q(\bbR^d)$ we use the \emph{$q$-Wasserstein distance}
\[
    W_q(\mu_1,\mu_2)
    := \inf_{X_1 \sim \mu_1, X_2 \sim \mu_2}
    \mathbb E[\|X_1-X_2\|^q]^{1/q}.
\]
The reference $\prior$, target $\post$, and all subsequently appearing conditional distributions are assumed to be absolutely continuous with respect to Lebesgue measure.
We will use the same notation for the probability measure and its density. 
Moreover, we assume that the likelihood function $\likeli$ in \eqref{eq:target_distribution} is bounded and satisfies
\[
    \esssup_{\prior} \likeli
    =
    \sup_{x\in\bbR^d} \likeli(x)
    \eqqcolon
    \supnorm{\likeli}
    < \infty.
\]

\section{Slice Sampling}
\label{sec:slice_sampling}

Slice sampling generates a $\post$-reversible Markov chain $(X_n)_{n\in \bbN}$ for $\post$ as in~\eqref{eq:target_distribution} by considering 
the \emph{slices} or \emph{slice sets}
\[
    S_u \coloneqq \{y \in \bbR^d \colon \likeli(y) > u\},
    \qquad u \in (0, \supnorm{\likeli}),
\]
as well as the associated \emph{slice distributions}
\[
    \slice(A) \coloneqq
    \frac{\prior(A \cap S_u)}{\prior(S_u)},
    \qquad 
    A \in \Bor(\bbR^d).
\]
Thus $\slice$ is the normalized restriction of the reference measure $\prior$ to the slice set $S_u$. 
Given the current state $X_n = x_n$, the transition mechanism for $X_{n+1}$ of slice sampling consists of two steps summarized in Algorithm~\ref{alg:iss}.

\begin{algorithm}[H]
    \caption{Ideal Slice Sampling (ISS)}
    \label{alg:iss}
    \textbf{Input:} current state $X_n=x_n\in \bbR^d$\\
    \textbf{Output:} next state $X_{n+1}= x_{n+1} $
    \begin{algorithmic}[1]
        \State Draw a sample $u\sim\Uv(0,\likeli(x_n))$.
        \State Draw the next state $X_{n+1} = x_{n+1}\sim\slice$.
    \end{algorithmic}
\end{algorithm}

The associated Markov kernel $\piss \colon \bbR^d \times \Bor(\bbR^d) \to [0,1]$ of the generated Markov chain is then given by
\[
    \piss(x,A) 
    = \frac{1}{\likeli(x)} \int_0^{\likeli(x)} \slice(A) \d u,
    \qquad 
    x\in \bbR^d, 
    A \in \Bor(\bbR^d).
\]

In practice, direct sampling from $\slice, u\in (0,\supnorm \likeli),$ is in general not feasible and, hence, can only be done approximately, for instance, via shrinkage-and-stepping-out procedures~\cite{neal_slice_2000} or via $\slice$-invariant Markov kernels in the framework of hybrid slice sampling~\cite{latuszynski_rudolf_hybrid_slice_2024}.
In this work, we study a novel ansatz for approximate sampling of the slice distributions using generative modeling: our approach is to construct a conditional transport map $T\colon (0,\supnorm{\likeli}) \times \bbR^d \to \bbR^d$ such that for all $u \in (0,\supnorm{\likeli})$
\[
    T(u,\cdot)_\# \prior \approx \slice.
\]
Given such a map, the second step of Algorithm~\ref{alg:iss} can be replaced by drawing $X \sim \prior$ and setting $X_{n+1} = T(u, X)$.
Once the transport has been learned, each sampling transition requires only a single evaluation of $\likeli(x_n)$ needed to sample the slice level.
In the following section, we describe how such a conditional transport can be learned via flow matching.

\section{Bayesian flow matching}
\label{sec:flow_matching}

Flow matching~\cite{lipman_flow_2023,liu2023flow,albergo2023building} is a generative learning method for constructing continuous transports between probability distributions.
Since slice sampling involves a family of target distributions $\slice$, $u\in(0,\supnorm{\likeli})$, we consider a conditional extension of flow matching, in which the velocity field additionally depends on a conditioning variable.
Such extensions have been studied, for instance, for simulation-based posterior inference~\cite{wildberger2023flow} and conditional generative modeling~\cite{zheng_guided_2023}. 
In the following, we adopt the random Bayesian flow matching (BFM) formulation described in~\cite{chemseddine_conditional_2025}.
 
Let $\mu_0\in\mcP_2(\bbR^d)$ be a reference distribution from which samples can be generated efficiently, and let $(Y,X_1) \sim \gemV$ be a pair of random variables on $\Y\times\bbR^d$, where $\Y\subseteq\bbR^k$ is a Borel set, $\ev{\|X_1\|^2}<\infty$ and the conditional distributions of $X_1$ given $Y=y\in \mc Y$ 
\[
    \mu_1^y := \gemV_{x\mid y}\in \mcP_2(\bbR^d)
\]
are the target distributions we want to sample.
To this end, we construct a family of transport maps $T^y\colon\bbR^d\to\bbR^d$, $y\in \mc Y$, satisfying
\[
    (T^y)_\#\mu_0=\mu_1^y \qquad \text{ for $\gemV_Y$-a. e. $y \in \mc Y$},
\]
where $\gemV_Y$ denotes the marginal of $\gemV$ in $Y$.
In Bayesian flow matching, and more generally for continuous normalizing flows, $T^y$ is given by the flow of an ordinary differential equation (ODE).
A sufficiently regular conditional velocity field $v\colon \vale \times \bbR^d \times  \Y\to \bbR^d$ induces, for each fixed $y\in\Y$, via the initial value problem
\begin{equation}
    \frac{\di}{\di t} \Phi_t^{v,y}(x) = v(t, \Phi_t^{v,y}(x),y),
    \qquad
    \Phi_0^{v,y}(x) = x
    \label{eq:flow_ode}
\end{equation}
a family of flow maps $\Phi_t^{v,y}\colon \bbR^d \to \bbR^d$, $y \in \mc Y$, $t\in [0,1]$.
If $X_0\sim \mu_0$, the terminal state $X_1^y := \Phi_1^{v,y}(X_0)$ follows the pushforward distribution $(\Phi_1^{v,y})_\# \mu_0$.
Thus, we need to find a conditional velocity field $v$ such that
\begin{equation}
    (\Phi_1^{v,y})_\# \mu_0 = \mu_1^y \qquad \text{ for $\gemV_Y$-a. e. $y \in \mc Y$}.
    \label{eq:fm_goal}
\end{equation}
Once such a velocity field has been found, samples from $\mu_1^y$ can be generated easily by drawing $X_0\sim\mu_0$ and numerically solving \eqref{eq:flow_ode} up to time $t=1$ for the given conditioning value $y\in\Y$.

To find such a velocity field, we consider the linear stochastic process
\begin{equation}
    \tX_t
    \coloneqq
    (1-t)X_0+tX_1,
    \qquad
    t\in\vale,
    \label{eq:interpolation}
\end{equation}
where $X_0\sim\mu_0$ and $(Y,X_1)\sim\gemV$ independently (although more general couplings are possible, see \cite{chemseddine_conditional_2025}).
By construction, its conditional marginal distributions $\tilde \mu_t^y \coloneqq \mc L(\tilde X_t\mid Y = y)$ provide a path $t \mapsto \tilde \mu_t^y$, $t\in[0,1]$, from $\tilde \mu_0^y = \mu_0$ to $\tilde \mu_1^y = \mu_1^y$.
However, the stochastic process $\tX_t$ is not causal, i.e., it does not satisfy pathwise an ODE, since $\tX_t$ depends on the initial $\tX_0 = X_0$ as well as the terminal state $\tX_1 = X_1$.
The idea of flow matching is now to find a suitable (conditional) velocity field which matches the ``slope'' of $\tX_t$, i.e., its pathwise derivative
\[
    \dot{\tX}_t
    \coloneqq \frac{\di}{\di t}\tX_t
    =
    X_1-X_0.
\] 
Averaging over all trajectories passing through $(t,x)$, conditional on $Y=y$, yields the \emph{ideal conditional velocity field}~\cite{liu2023flow}
\begin{equation}
    v^\star(t,x,y) 
    \coloneqq 
    \ev{\dot \tX_t \mid \tilde X_t = x, Y = y}
    \label{eq:ideal_vf}
\end{equation}
For $\gemV_Y$-a.e.\ $y\in\Y$, the pair $(\tilde\mu_t^y, v^\star(t,\cdot,y))$ satisfies the continuity equation (CE) 
\[
    \partial_t \mu_t^y + \operatorname{div}\bigl(v^\star(t,\cdot,y)\,\mu_t^y\bigr) = 0
\]
in the distributional sense~\cite[Thm. 6.3]{wald_flow_2025}, and under suitable regularity conditions on $v^\star$ ensuring existence and uniqueness of the associated ODE flow, the flow generated by~\eqref{eq:flow_ode} reproduces the marginals $\mu_t^y$, see~\cite[Thm. 3.3]{liu2023flow}.
In particular, $(\Phi_1^{v^\star,y})_\# \mu_0 = \mu_1^y$ for $\gemV_Y$-a. e. $y \in \mc Y$, i.e., $v = v^\star$ solves~\eqref{eq:fm_goal}.

It remains to compute or approximately learn $v^\star$. By means of the conditional expectation 
$v^\star$ 
minimizes the flow matching objective 
\begin{equation}
	\BFM(v) 
	\coloneqq 
	\int_0^1 
	\ev{\bigl\| X_1 - X_0 - v(t, \tX_t, Y) \bigr\|^2}
	\di t,
	\label{eq:bfm_loss}
\end{equation}
see~\cite[Sec.~7, Eq.~(12)]{chemseddine_conditional_2025}.
Thus, we can learn a neural network approximation $v_\theta\colon \vale \times \bbR^d \times  \Y\to \bbR^d$ to $v^\star$ by determining its parameters $\theta \in \Theta \subseteq \bbR^p$ via minimizing an empirical variant of $\BFM$, namely, 
\begin{equation}
	\BFM_N(v_\theta) 
	\coloneqq 
	\frac{1}{N}\sum_{i=1}^N
	\Bigl\| x_1^{(i)} - x_0^{(i)} 
	- v_\theta\bigl(t^{(i)},\, 
	(1-t^{(i)})\, x_0^{(i)} + t^{(i)} x_1^{(i)},\, 
	y^{(i)}\bigr) \Bigr\|^2,
	\label{eq:bfm_loss_emp}
\end{equation}
where $t^{(i)}$, $x_0^{(i)}$, and $(y^{(i)}, x_1^{(i)})$, $i=1,\ldots, N$, denote independent samples from $\Uv(0,1)$, $\mu_0$, and $\gemV$, respectively.
Minimization w.r.t.~$\theta$ is then carried out by (stochastic) gradient methods.

The approximation quality of the learned flow $v_\theta$ regarding $(\Phi_1^{v_\theta, y})_\# \mu_0 \approx \mu_1^y$ can be quantified \eqref{eq:bfm_loss_emp} Wasserstein distance. 
Applying the error bound of~\cite[Thm.~1]{benton_error_2024} to the conditional transport problem for fixed $y$ yields the following.

\begin{proposition}[adapted from~{\cite[Thm.~1]{benton_error_2024}}]
    \label{prop:fm_error}
    Let $v^\star$ be the ideal conditional velocity field and suppose that for $\gemV_Y$-a.e.\ $y\in\Y$ the flows associated with $v^\star(\cdot,\cdot,y)$ and $v_\theta(\cdot,\cdot,y)$ satisfy the existence, uniqueness, and regularity assumptions of~\cite[Thm.~1]{benton_error_2024}.
    Assume further that for $\gemV_Y$-a.e.\ $y\in\Y$ $v_\theta(t,\cdot,y)$ is $L_{t,y}$-Lipschitz continuous and that there exists $\varepsilon_y>0$ such that 
    \[
        \int_0^1
        \ev{
            \bigl\|
                v_\theta(t,\tX_t,y)
                -
                v^\star(t,\tX_t,y)
            \bigr\|^2
            \mid
            Y =y
        }
        \di t
        \le
        \veps_y^2.
    \]
    Then we have for $\gemV_Y$-a.e.\ $y\in\Y$
    \[
        W_2\bigl((\Phi_1^{v_\theta,y})_\# \mu_0,\, \mu_1^y\bigr)
        \le 
        \veps_y \exp\left(\int_0^1 L_{t,y} \,\di t\right).
    \]
\end{proposition}

\section{Flow-based Slice Sampling}
\label{sec:FB_SS}

We now apply Bayesian flow matching to learn the slice distributions $\slice$.
To this end, we need a joint distribution $\join$ on $\bbR^d\times(0,\supnorm{\likeli})$ whose conditioning variable is the slice level $u \in (0, \supnorm{\likeli})$ and whose conditionals $\join_{x\mid u}$ coincide with $\slice$. 
The following result identifies such a $\join$ (the proof is a straightforward calculation and therefore omitted here).

\begin{proposition}
    \label{prop:joint_slice}
      Under the standing assumptions of Section~\ref{sec:slice_sampling}, define the probability measure $\join$ on $\bbR^d\times(0,\supnorm{\likeli})$ by
    \[
        \join(\di x \, \di u)
        \coloneqq 
        \frac{1}{Z}\,
        \1_{(0,\likeli(x))}(u) \, \prior(\di x) \, \di u.
    \]
    Then the $x$-marginal of $\join$ is $\post$, and for every
    $u\in(0,\supnorm{\likeli})$, we have 
    $
        \join_{x\mid u}
        =
        \slice.
    $
\end{proposition}
 
Although, Proposition~\ref{prop:joint_slice} identifies the joint distribution required for training it also reveals a fundamental obstacle.
Sampling from $\join$ by first drawing the marginal in $x$ and then the conditional $\join_{u \mid x} = \Uv(0, \likeli(x))$ would require samples from the marginal $\join_x = \post$, which is precisely the distribution we are trying to sample from.
We resolve this issue by a $\prior$-based self-normalized importance sampling~\cite{owen_monte_2013} (SNIS) strategy for empirically approximating the expected risk outlined in Algorithm \ref{alg:snis_training}. 

\begin{algorithm}[H]
    \caption{SNIS-based training of the conditional velocity field}
    \label{alg:snis_training}
    \textbf{Input:} parametrized velocity field 
    $v_\theta\colon \vale \times \bbR^d \times (0,\supnorm{\likeli}) 
    \to \bbR^d$, sample size $N$\\
    \textbf{Output:} trained parameters $\hat\theta_N^\star$
    \begin{algorithmic}[1]
        \State Draw samples $x_0^{(i)}, x_1^{(i)} \sim\prior$ and $t^{(i)} \sim\Uv(0,1)$, \ $i = 1,\ldots,N$.
        \State Draw $u^{(i)}\sim\Uv\bigl(0, \likeli(x_1^{(i)})\bigr)$, \ $i = 1,\ldots,N$.
        \State Compute the normalized importance weights
        \[
            w_i = \frac{\likeli\bigl(x_1^{(i)}\bigr)}
            {\sum_{j=1}^N \likeli\bigl(x_1^{(j)}\bigr)},
            \qquad i = 1,\ldots,N.
        \]
        \State Define the SNIS empirical loss
        \[
            \widehat{\BFM}_N(\theta)
            \coloneqq
            \sum_{i=1}^N w_i
            \Bigl\|
                x_1^{(i)}-x_0^{(i)}
                -
                v_\theta\bigl(
                    t^{(i)},
                    (1-t^{(i)})x_0^{(i)}+t^{(i)}x_1^{(i)},
                    u^{(i)}
                \bigr)
            \Bigr\|^2.
        \]
        \State Starting from an initialization $\theta_0$, minimize $\widehat{\BFM}_N(\theta)$ using stochastic gradient optimization and denote the resulting parameters by $\hat\theta_N$.
    \end{algorithmic}
\end{algorithm}

With the trained velocity field $\hat v \coloneqq v_{\hat\theta_N}$, we define the \emph{approximate slice distributions}
\begin{equation}
    \sliceApp 
    \coloneqq 
    \bigl(\Phi_1^{\hat v,u}\bigr)_\# \prior,
    \qquad
    u \in (0, \supnorm{\likeli}),
    \label{eq:approx_slice}
\end{equation}
i.e., the pushforward of the reference measure $\prior$ under the flow map of the learned field at level $u$.
Replacing the exact slice distributions $\slice$ in step~2 of Algorithm~\ref{alg:iss} by their flow matching approximations~\eqref{eq:approx_slice} yields the \emph{Flow-based Slice Sampler} (FB-SS), summarized in Algorithm~\ref{alg:fbss}.
\begin{algorithm}[H]
    \caption{Flow-based Slice Sampling (FB-SS)}
    \label{alg:fbss}
    \textbf{Input:} current state $X_n = x_n \in \bbR^d$, trained velocity field $\hat v$\\
    \textbf{Output:} next state $X_{n+1} = x_{n+1}$
    \begin{algorithmic}[1]
        \State Draw a sample $u\sim \Uv(0, \likeli(x_n))$. 
        \State Draw a sample $\hat x_0 \sim\prior$ and set $x_{n+1} = \Phi_1^{\hat v,u}(\hat x_0)$, i.e., draw the next state according to $\sliceApp$.
    \end{algorithmic}
\end{algorithm}
 
Sampling from $\sliceApp$ is straightforward.
Draw $\hat x_0 \sim \prior$ and solve the ODE $\dot x_t = \hat v(t, x_t, u)$ with initial value $\hat x_0$ numerically up to time $t = 1$, e.g., by an explicit Euler scheme.
In particular, each transition step of FB-SS requires only a single evaluation of $\likeli$, in step~1.
The transition kernel of FB-SS is then given by
\begin{equation}
    \pfb(x, A)
    =
    \frac{1}{\likeli(x)}
    \int_0^{\likeli(x)} \sliceApp(A) \d u,
    \qquad 
    x \in \bbR^d, \quad A \in \Bor(\bbR^d).
    \label{eq:fbss_kernel}
\end{equation}

In the ideal case that the SNIS-based training recovers the ideal conditional velocity field, i.e., $\hat v = v^\star$, we have $\sliceApp=\slice$ for almost every $u$. 
Consequently, $\pfb=\piss$, and hence $\post$ would be the invariant measure of $\pfb$.
However, in practice, we cannot expect $\hat v = v^\star$ so that $\sliceApp$ generally differs from $\slice$.
Consequently, $\pfb$ is not necessarily $\post$-invariant, introducing a bias, which we quantify next. 

The first step is to control the distance between the transition kernels $\piss$ and $\pfb$, which follows from the error analysis of flow matching~\cite{benton_error_2024} applied conditionally on the slice level.

\begin{lemma}
    \label{lem:kernel_error}
    Let $\hat v$ 
    denote the trained conditional velocity field obtained from   Algorithm~\ref{alg:snis_training}, and let $v^\star(t,x,u) \coloneqq \ev{X_1 - X_0 \mid \tX_t = x,\, U = u}$ denote the conditional ideal velocity field, where $X_0 \sim \prior$, $(X_1, U) \sim \join$, and $\tX_t = (1-t)X_0 + tX_1$.
    Assume that, for almost every $u\in(0,\supnorm{\likeli})$, the assumptions of    Proposition~\ref{prop:fm_error} are satisfied for the conditional flow matching problem with target $\slice$.
    Define
    \begin{align*}
        \hat\veps
        &\coloneqq
        \operatorname*{ess\,sup}_{u\in(0,\supnorm{\likeli})}
        \left(
        \int_0^1
        \ev{
            \left\|
                \hat v(t,\tX_t,u)
                -
                v^\star(t,\tX_t,u)
            \right\|^2
            \,\middle|\, U=u
        }
        \di t
        \right)^{1/2},
        \\
        \hat Z
        &\coloneqq
        \sup_{u\in(0,\supnorm{\likeli})}
        \int_0^1
        \Lip\bigl(\hat v(t,\cdot,u)\bigr)\,\di t.
    \end{align*}
    Then we have
    \[
        \sup_{x\in\bbR^d}
        W_1\bigl(
            \piss(x,\cdot),
            \pfb(x,\cdot)
        \bigr)
        \le
        \hat\veps\,\exp(\hat Z).
    \]
    
\end{lemma}

\begin{proof}
    By the Kantorovich--Rubinstein duality of the $1$-Wasserstein distance \cite[Remark 6.5]{Villani2009} we have
    \begin{align*}
        W_1\bigl(
            \piss(x,\cdot),
            \pfb(x,\cdot)
        \bigr)
        &=
        \sup_{\Lip(f)\leq 1}
        \left|
            \int_{\bbR^d}
            f(y)\,
            \bigl(\piss(x,\di y)-\pfb(x,\di y)\bigr)
        \right|.
    \end{align*}
    Using the representations of $\piss$ and $\pfb$, we obtain for every $f$ with $\Lip(f)\leq 1$,
    \begin{align*}
        &\left|
            \int_{\bbR^d} f(y)\,\piss(x,\di y)
            -
            \int_{\bbR^d} f(y)\,\pfb(x,\di y)
        \right|
        \\
        &\qquad\leq
        \frac{1}{\likeli(x)}
        \int_0^{\likeli(x)}
        \left|
            \int_{\bbR^d}
            f(y)\,
            \bigl(\slice(\di y)-\sliceApp(\di y)\bigr)
        \right|
        \di u
        \\
        &\qquad\leq
        \frac{1}{\likeli(x)}
        \int_0^{\likeli(x)}
        W_1(\slice,\sliceApp)\,\di u,
    \end{align*}
    where the last inequality follows again from Kantorovich--Rubinstein duality. 
    Taking the supremum over all $1$-Lipschitz functions yields
    \[
        W_1\bigl(\piss(x,\cdot),\pfb(x,\cdot)\bigr)
        \leq
        \frac{1}{\likeli(x)}
        \int_0^{\likeli(x)}
        W_1(\slice,\sliceApp)\,\di u.
    \]
    Since $W_1\leq W_2$, it follows that
    \begin{align*}
        W_1\bigl(\piss(x,\cdot),\pfb(x,\cdot)\bigr)
        &
        \leq
        \operatorname*{ess\,sup}_{u\in(0,\supnorm{\likeli})}
        W_1(\slice,\sliceApp)
      \leq
        \operatorname*{ess\,sup}_{u\in(0,\supnorm{\likeli})}
        W_2(\slice,\sliceApp)
    \end{align*}
    and by Proposition~\ref{prop:fm_error} we can bound for almost every $u\in(0,\supnorm{\likeli})$  
    \[
        W_2(\slice,\sliceApp)
        \leq
        \hat\veps\exp(\hat Z),
    \]
    which yields the statement.
 \end{proof}
 
How the error in the transition kernel propagates to an error in the invariant measure can be quantified by an perturbation argument from \cite{rudolf_schweizer_2018} which states then our main result.

\begin{theorem}
    \label{thm:bias}
    Let $\postApp \in \mc P_1(\bbR^d)$ be an invariant distribution of $\pfb$ and assume that $\piss$ is Wasserstein ergodic, i.e. there exist $\beta\in[0,1)$ and $C\in(0,\infty)$ with $C\beta<1$ such that
    \[
        \tau(\piss)
        \coloneqq
        \sup_{\substack{x,y\in\bbR^d\\x\neq y}}
        \frac{
            W_1\bigl(\piss(x,\cdot),\piss(y,\cdot)\bigr)
        }{
            \|x-y\|
        }
        \le
        C\beta.
    \]
    Then, we have with $\hat\veps$ and $\hat Z$ as in Lemma \ref{lem:kernel_error} that
    \[
        W_1\bigl(\post,\postApp\bigr)
        \le
        \frac{1}{1-C\beta}\,
        \hat\veps\,\exp(\hat Z).
    \]
\end{theorem}

\begin{proof}
    Since $\post$ is invariant under $\piss$ and $\postApp$ is invariant under $\pfb$, the triangle inequality yields
    \begin{align*}
        W_1(\post,\postApp)
        &=
        W_1(\post\piss,\postApp\pfb)
        \le
        W_1(\post\piss,\postApp\piss)
        +
        W_1(\postApp\piss,\postApp\pfb).
    \end{align*}
    For the first term, the contractivity property of the Wasserstein ergodicity coefficient~\cite[Prop.~2.1]{rudolf_schweizer_2018} gives
    \[
        W_1(\post\piss,\postApp\piss)
        \le
        \tau(\piss)\,
        W_1(\post,\postApp)
        \le
        C\beta\,W_1(\post,\postApp).
    \]
    For the second term, the Kantorovich--Rubinstein duality yields
    \begin{align*}
        W_1(\postApp\piss,\postApp\pfb)
        &=
        \sup_{\Lip(f)\leq 1}
        \left|
            \int_{\bbR^d}
            \int_{\bbR^d}
            f(y)\,
            \bigl(
                \piss(x,\di y)-\pfb(x,\di y)
            \bigr)
            \postApp(\di x)
        \right|
        \\
        &\leq
        \int_{\bbR^d}
        W_1\bigl(
            \piss(x,\cdot),
            \pfb(x,\cdot)
        \bigr)
        \,
        \postApp(\di x)
        \\
        &\leq
        \hat\veps\,\exp(\hat Z),
    \end{align*}
    where the last inequality follows from Lemma~\ref{lem:kernel_error}.
    Consequently,
    \[
        W_1(\post,\postApp)
        \le
        C\beta\,W_1(\post,\postApp)
        +
        \hat\veps\,\exp(\hat Z).
    \]
    Since $C\beta<1$, rearranging gives
    \[
        W_1(\post,\postApp)
        \le
        \frac{1}{1-C\beta}\,
        \hat\veps\,\exp(\hat Z).
    \]
\end{proof}

We emphasize that the SNIS objective controls an average training error, whereas the bound above assumes uniform control over the slice levels.

\section{Adjusted Flow-based Slice Sampling}
\label{sec:AFB-SS}

The bias of FB-SS is due to the approximation of the slice distributions $\slice$ by $\sliceApp$ in step~2 of Algorithm~\ref{alg:iss}. 
A common way to correct for such a bias is Metropolization.
To this end, we use $\sliceApp$ as proposal distribution for an independent Metropolis--Hastings (IMH) step targeting $\slice \propto \mathbf 1_{S_u}(x) \prior$. 
For each $x\in\bbR^d$ and $u \in (0,\likeli(x))$ the corresponding IMH acceptance probability is then given by
\begin{equation}
    \label{eq:afbss_acceptance}
    \alpha_u(x,y)
    =
    \begin{cases}
        \displaystyle
        \min\left\{
            1,
            \frac{\prior(y)\sliceApp(x)}
                 {\prior(x)\sliceApp(y)}
        \right\},
        & y\in S_u \text{ and } \sliceApp(y)>0,
        \\[1.2ex]
        0,
        & \text{otherwise}.
    \end{cases}
\end{equation}
The resulting \emph{Adjusted Flow-based Slice Sampler} (AFB-SS) is summarized in Algorithm~\ref{alg:afbss}. 
Its transition kernel is given by
\[
    \pafb(x,A) = \frac{1}{\likeli(x)}\int_0^{\likeli(x)} P_u(x,A) \d u,
    \qquad x\in\bbR^d, A\in \Bor(\bbR^d),
\]
where
\[
    P_u(x,A) = \int_A \alpha_u(x,y) \sliceApp(y) \d y + \1_A(x) r_u(x),
    \qquad 
    x\in\bbR^d, A\in \Bor(\bbR^d),
\]
with
$
    r_u(x) = 1- \int_{\bbR^d} \alpha_u(x,y) \sliceApp(y) \d y
$
denotes the IMH kernel on the slice $S_u$. Since $P_u$ is by construction $\slice$-reversible, see~\cite[Sec.~2.3]{tierney_markov_1994}, we obtain the $\post$-reversibility of $\pafb$ by \cite[Lemma 1]{latuszynski_rudolf_hybrid_slice_2024}. 
Thus, $\pafb$ has $\post$ as invariant distribution independently of the quality of the learned flow matching approximation.

\begin{algorithm}[H]
    \caption{Adjusted Flow-based Slice Sampling (AFB-SS)}
    \label{alg:afbss}
    \textbf{Input:} current state $X_n = x_n \in \bbR^d$, trained 
    velocity field $\hat v$\\
    \textbf{Output:} next state $X_{n+1} = x_{n+1}$
    \begin{algorithmic}[1]
        \State Sample $u\sim \Uv(0, \likeli(x_n))$. 
        \State Draw $\hat x_0 \sim \prior$ and set 
        $y = \Phi_1^{\hat v,u}(\hat x_0)$.
        \State For uniform $a \sim \Uv(0,1)$ set $x_{n+1} = y$ if $a \le \alpha_u(x_n, y)$, and $x_{n+1} = x_n$ otherwise.
    \end{algorithmic}
\end{algorithm}

The correction requires evaluating the proposal density $\sliceApp$ both at the proposal $y$ and the current state $x$.
This density can be computed using the continuity equation
\begin{equation}
    \partial_t \mu_{t,u}(x)
    + \nabla_x\cdot\bigl(\mu_{t,u}(x)\,\hat v(t,x,u)\bigr)
    = 0.
    \label{eq:continuity}
\end{equation}
Along a trajectory $x_t = \Phi_t^{\hat v(\cdot,\cdot,u)}(x_0)$, the instantaneous change-of-variables formula~\cite[Thm.~1]{chen_neural_2019} implies that the log-density $p_t \coloneqq \log \mu_{t,u}(x_t)$ satisfies
\begin{equation}
    \frac{\di}{\di t}p_t
    = - \nabla_x \cdot \hat v(t, x_t, u),
    \qquad
    p_0 = \log \prior(x_0).
    \label{eq:density_ode}
\end{equation}
Integrating~\eqref{eq:density_ode} from $t=0$ to $t=1$ yields the log-density at the endpoint $y = x_1$,
\begin{equation}
    \log \sliceApp(y)
    = \log \prior(x_0)
    - \int_0^1 \nabla_x \cdot \hat v(t, x_t, u)\,\di t.
    \label{eq:log_density}
\end{equation}
For the proposal $y$, this density  can be evaluated in parallel to the forward integration of the flow ODE. 
For the current state $x$, however, the density has to be evaluated w.r.t.~to the velocity field at the newly sampled slice level $u$, which generally differs from the level at which $x$ was generated in the previous iteration.  
It must therefore be recomputed by integrating the flow at level $u$ backward from state $x$ at time $t=1$ to recover its corresponding initial point $x_0$, while accumulating the divergence term along the trajectory.
In the numerical experiments, the flow and density equations are discretized and solved numerically.
Thus, an additional numerical integration error remains in practice which may introduce again a bias.
However, if the numerical integration of flow and density equations is sufficiently accurate, this bias is negligible.

\section{Numerical Experiments}
\label{sec:numerics}

We illustrate the behavior of the proposed samplers on two numerical test problems with Gaussian priors $\prior$. 
As benchmarks, we use elliptical slice sampling (ESS)~\cite{murray_elliptical_2010}, a tuning-free and dimension-robust slice sampling variant for target distributions w.r.t.~Gaussian priors, and transport elliptical slice sampling (TESS)~\cite{cabezas_transport_2023}, which combines elliptical slice with learning an invertible transport map turning the target $\post$ approximately into a standard Gaussian measure.
To quantify the sampling efficiency, we use the effective sample size $N_{\mathrm{eff}}$.
For a stationary Markov chain $(X_k)$ of length $N$ and a quantity of interest $f\colon \bbR^d \to \bbR$, it is given by
\begin{equation}
    N_{\mathrm{eff}}(f)=\frac{N}{1+2\sum_{k=1}^{\infty}\operatorname{Corr}\bigl(f(X_1),f(X_{1+k})\bigr)}.
    \label{eq:neff}
\end{equation}
We estimate $N_{\mathrm{eff}}(f)$ separately for each chain after burn-in.
A large $N_{\mathrm{eff}}$ indicates low autocorrelation, but does not exclude a bias.
In both examples, all chains of FB-SS and AFB-SS use one trained velocity field per target. The results are conditional on this field and do not reflect the variability across training runs.

\subsection{2D test example}
\label{subsec:2d_example}

We first consider a two-dimensional nonlinear inverse problem for which the target distribution can be evaluated on a sufficiently fine grid.
This allows us to directly assess the bias of FB-SS and quantify the effect of the MH correction in AFB-SS.

To this end, we consider inferring an unknown $x\in\bbR^2$ given noisy data
\begin{equation}
    y = G(x) + \varepsilon,
    \qquad
    G(x)
    :=
    \begin{pmatrix}
        x_1^2-x_2^2\\
        2x_1x_2
    \end{pmatrix},
    \qquad
    \varepsilon\sim\Nv(0,\sigma^2\,I_2),
    \qquad
    \sigma = 0.7
\end{equation}
and assuming a standard normal prior $\prior=\Nv(0,I_2)$.
We use $x_{\mathrm{true}}=(1,1)^\top$ to generate synthetic noisy observation $y_{\mathrm{obs}} = (0.135813,\,3.512961)^\top$.
The resulting posterior distribution for $x$ is then of the form \eqref{eq:target_distribution} with likelihood given by
\[
    \likeli(x)
    =
    \exp\left(
        -\frac{1}{2\sigma^2}
        \|G(x)-y_{\mathrm{obs}}\|^2
    \right).
\]
Since both $G$ and the prior density $\prior$ are symmetric at $0$, the posterior is symmetric as well and, in fact, bimodal.

The conditional velocity field $\hat v$ is obtained by Algorithm~\ref{alg:snis_training}. 
As ansatz for $\hat v$ we use a fully connected neural network with three hidden layers of width $128$ and ReLU activation function. 
The training is performed with the Adam optimizer using a learning rate of $10^{-3}$, a batch size of $256$, and $10^5$ optimization steps. 
During slice sampling, the learned flow is integrated using the explicit Euler method with step size $h_{\mathrm{ODE}}=0.01$ and the flow density required by AFB-SS is computed with $h_{\mathrm{div}}=0.005$.

\begin{figure}[t]
    \centering
    \includegraphics[width=0.95\textwidth]{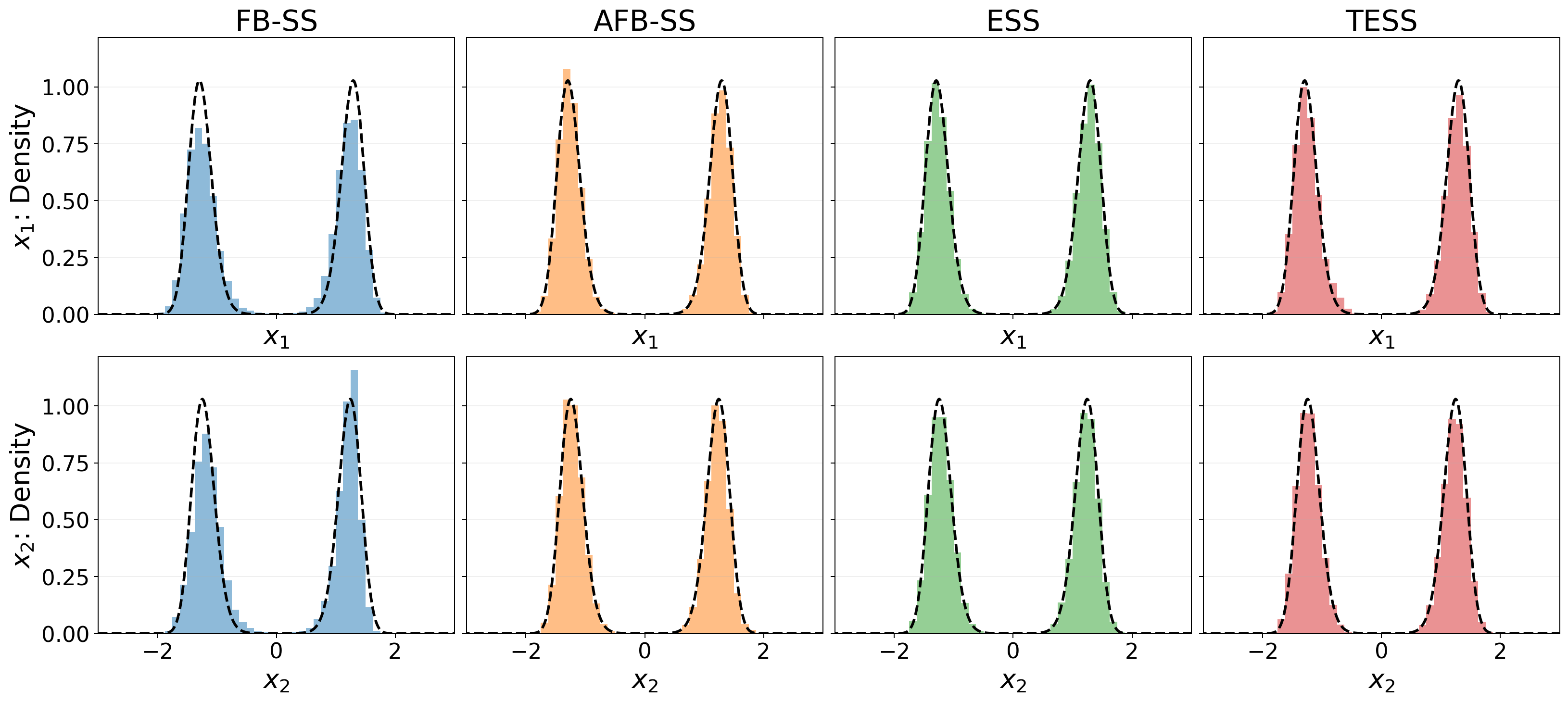}
    \caption{Empirical marginal distributions in the two-dimensional test problem for FB-SS, AFB-SS, ESS, and TESS, and posterior marginal density (dashed line).}
    \label{fig:2d_hist}
\end{figure}

We compare FB-SS and AFB-SS using the same trained velocity field $\hat v$ to the benchmark algorithms ESS and TESS.
For each method we run eight independent Markov chains initialized at random states, each of length $N = 10\,000$ with a burn-in of $1\,000$.
Figure~\ref{fig:2d_hist} compares the obtained empirical marginal distributions to the true posterior marginals which were computed numerically on a uniform $600\times 600$ grid over $[-5,5]^2$. 
The FB-SS marginals deviate visibly from the reference, indicating a bias, whereas the marginals of AFB-SS, ESS, and TESS agree closely with it.

To quantify the bias of FB-SS
we consider Monte Carlo estimation of the posterior mean $\post(f)$ of $f(x)=\|x\|^2$.
For each chain $j=1,\dots,8$, we compute the error of its sample mean using a numerically computed reference value $\mu_{\mathrm{ref}}\approx\post(f)$ (via composite trapezoidal rule on the same grid as above),
$
    \Delta^{(j)}
    \coloneqq
    \frac{1}{N}\sum_{k=1}^{N} f(X_k^{(j)})-\mu_{\mathrm{ref}},
$
where $X_k^{(j)}$ denotes the $k$th state after burn-in.
Table~\ref{tab:2d} reports the mean error $\overline\Delta\coloneqq\frac18\sum_{j=1}^{8}\Delta^{(j)}$ together with its standard error computed from the eight values $\Delta^{(j)}$, as well as the effective sample size $N_{\mathrm{eff}}(f)$, computed for each chain separately and averaged over the eight chains.
FB-SS shows a systematic error of $-0.153$, while the MH correction reduces this error, although a small deviation of $-0.022$ remains for AFB-SS.
For ESS and TESS $\overline\Delta$ is within one standard error.
At the same time, FB-SS has the largest effective sample size, i.e., results in the fastest mixing Markov chain, although with a noticeable bias here. 

\begin{table}[t]
    \centering
    \caption{Results for $f(x)=\|x\|^2$ in the two-dimensional example, based on eight chains of length $N=10\,000$.
    Error: deviation of the mean over all chains from $\mu_{\mathrm{ref}}=3.188$ ($\pm$ standard error from the eight chain means).
    $N_{\mathrm{eff}}(f)$: effective sample size averaged over the eight chains.}
    \label{tab:2d}
    \begin{tabular}{lcc}
        \hline
        Method & Error & $N_{\mathrm{eff}}(f)$\\
        \hline
        FB-SS  & $-0.153\pm0.002$ & $4\,028$\\
        AFB-SS & $-0.022\pm0.005$ & $2\,439$ \\
        ESS    & $-0.001\pm0.006$ & $1\,960$ \\
        TESS   & $-0.008\pm0.010$ & $2\,805$ \\
        \hline
    \end{tabular}
\end{table}

\subsection{Bayesian inverse problem}

We next consider a higher-dimensional Bayesian inverse problem for which the number of unknowns can be varied systematically. 
Let $D=[0,1]$ and consider the boundary value problem
\begin{equation}
    -\frac{\di}{\di\tau}
    \left(
        \exp(u(\tau,x))
        \frac{\di}{\di\tau}q(\tau,x)
    \right)
    =0,
    \qquad
    q(0,x)=0,
    \qquad
    q(1,x)=2.
    \label{eq:bvp}
\end{equation}
The unknown function is parametrized by
\[
    u(\tau,x)
    =
    \frac{\sqrt{2}}{\pi}
    \sum_{k=1}^d
        x_k\sin(k\pi\tau),
    \qquad
    x\in\bbR^d,
\]
with Gaussian prior $\prior = \Nv(0,\Sigma)$, $\Sigma = \operatorname{diag}(k^{-2}:k=1,\ldots,d)$.
The solution of~\eqref{eq:bvp} is given by
$
    q(\tau,x)
    =
    2
        \int_0^\tau \exp(-u(t,x))\,\di t /
        \int_0^1 \exp(-u(t,x))\,\di t
$
where the integrals are approximated numerically by the trapezoidal rule with grid width $h_q=2^{-11}$.
We observe the solution $q$ at $\tau_i=(2i-1)/8$, $i=1,\dots, 4$, according to $y_i=q(\tau_i,x)+\varepsilon_i$ with $\varepsilon\sim\Nv(0,\sigma^2I_4)$ and $\sigma=0.1$.
Thus, with $G(x)=(q(\tau_i,x))_{i=1}^4$, the likelihood $\likeli$ is proportional to
$\exp\bigl(-\|y-G(x)\|^2/(2\sigma^2)\bigr)$.
The observed data are generated from $x_{\mathrm{true}}=(0,1,0,\ldots,0)^\top$ with a single noise realization, which is kept fixed for all $d$. 
Hence, the data $y$ do not depend on $d$.

We compare FB-SS, AFB-SS, ESS and TESS for $d\in\{2,3,4,5,10,15,25,35,$ $50,75,100\}$.
For each $d$ and each sampler, we run $100$ chains with $1\,000$ burn-in steps and $10\,000$ retained samples. 
The $100$ initial states are drawn from the prior and are the same for all four samplers.
Learning the conditional velocity field follows the same training procedure as in Section~\ref{subsec:2d_example}, but now the one  hidden layer has width $256$. The learned flow is evaluated using explicit Euler integration with $h_{\mathrm{ODE}}=0.01$, while the flow density required by AFB-SS is computed using $h_{\mathrm{div}}=0.005$.
We consider the quantity of interest $f(x)=\int_0^1\exp(u(t,x))\,\di t$, which depends on the full parameter vector. 

\begin{figure}[t]
    \centering
    \begin{minipage}[t]{0.48\textwidth}
        \centering
        \includegraphics[width=\textwidth]{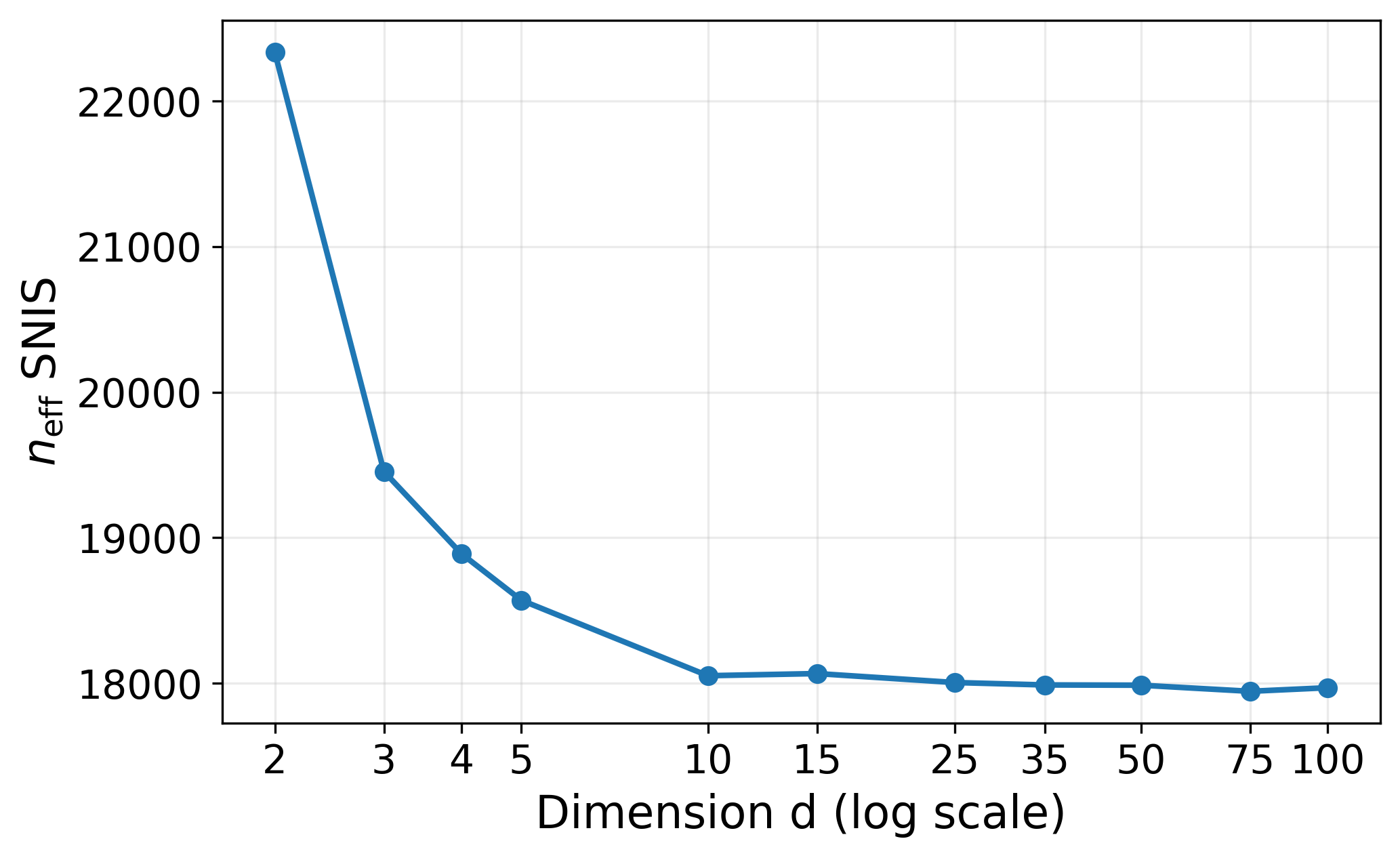}
        
    \end{minipage}
    \hfill
    \begin{minipage}[t]{0.48\textwidth}
        \centering
        \includegraphics[width=\textwidth]{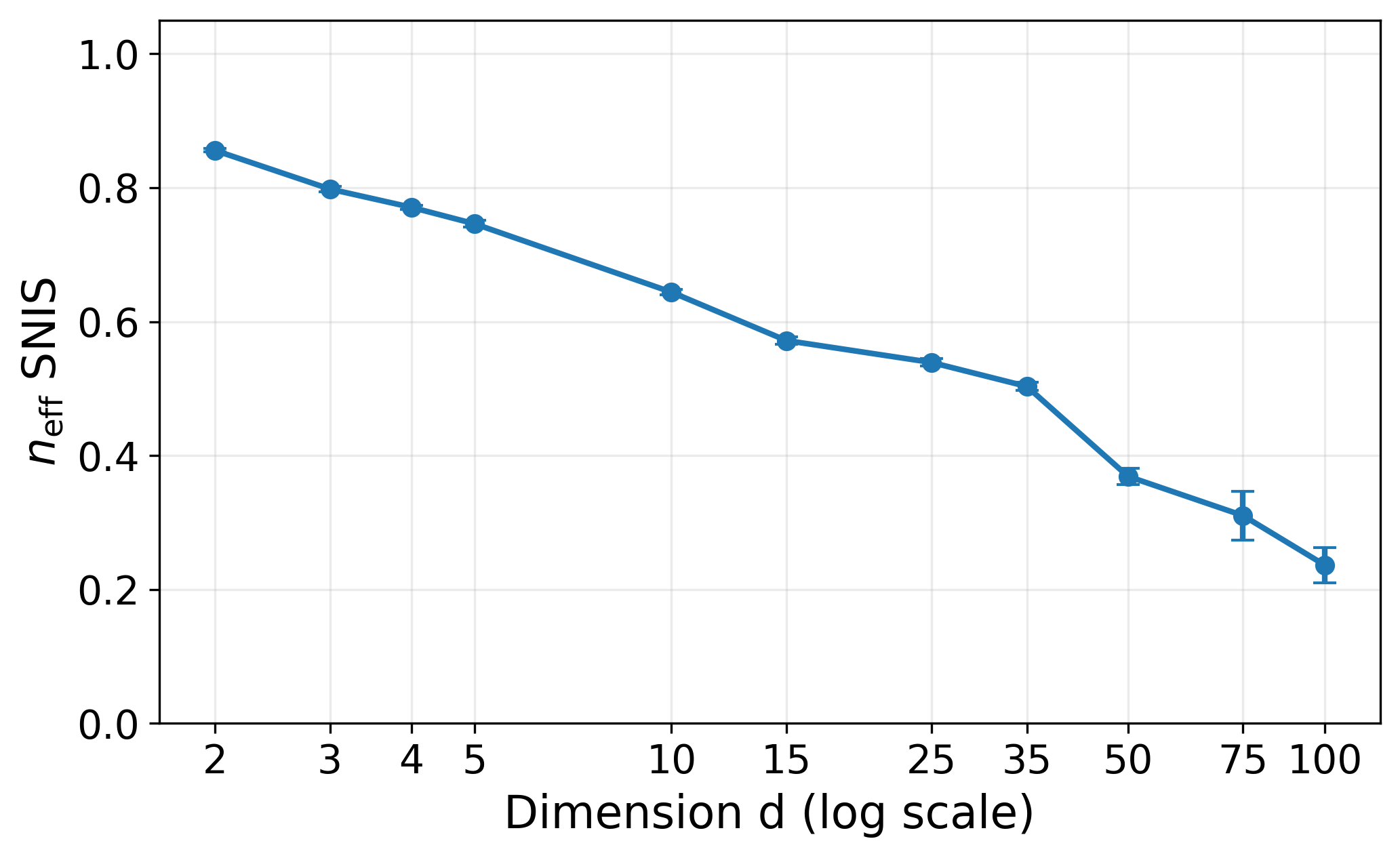}

    \end{minipage}
    \caption{
    Left: Effective sample size of the SNIS weights for $100\,000$ prior samples, averaged over ten independent sets.
    Right: Mean acceptance probability of AFB-SS, shown as mean $\pm$ one standard deviation over $100$ chains.}
    \label{fig:bvp_scaling}
\end{figure}

Figure~\ref{fig:bvp_scaling} shows two diagnostics of the learned flow.
The left panel shows the effective sample size of the self-normalized importance weights, $N_{\mathrm{eff}}^{\mathrm{SNIS}}=\bigl(\sum_{i=1}^M w_i^2\bigr)^{-1}$ with $\sum_{i=1}^M w_i=1$, for $M=100\,000$ prior samples. The SNIS effective sample size decreases from about $22\,300$ for $d=2$ to about $18\,000$ for $d\geq 10$ and then remains stable. This shows that the SNIS-training ansatz for training does note deteriorate as $d$ increases in this example.

The right panel of Figure~\ref{fig:bvp_scaling} shows the mean acceptance probability of AFB-SS.
This quantifies how well the learned transport approximates the slice distributions relevant to the Markov chain.
Here, the mean acceptance probability of AFB-SS decreases from $0.86$ ($d=2$) to $0.24$ ($d=100$) indicating that flow matching has increasingly difficulties to learn the slice distributions. 

\begin{figure}[t]
    \centering
    \begin{minipage}[t]{0.47\textwidth}
        \centering
        \includegraphics[width=\textwidth]{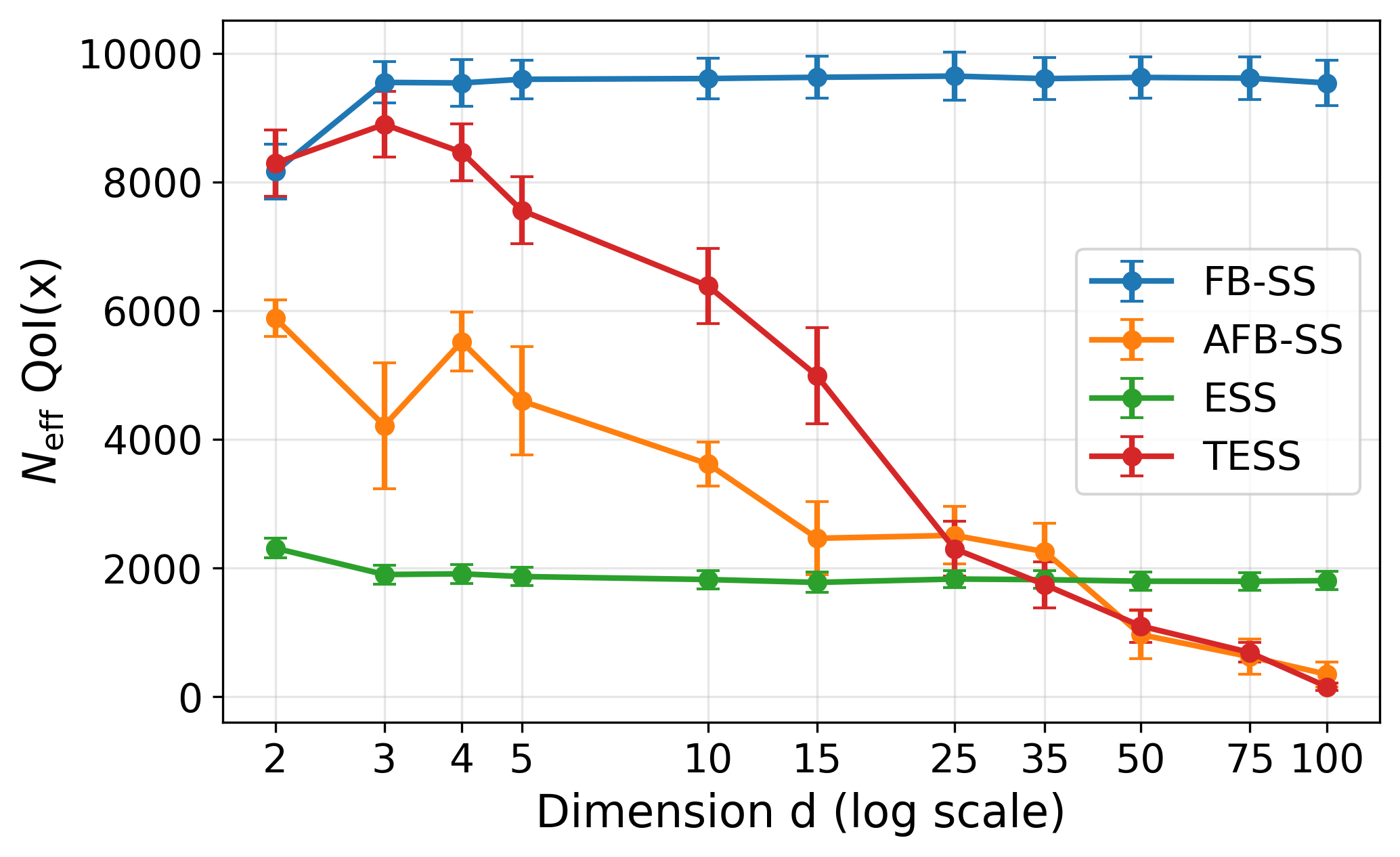}
        \end{minipage}
    \hfill
    \begin{minipage}[t]{0.47\textwidth}
        \centering
        \includegraphics[width=\textwidth]{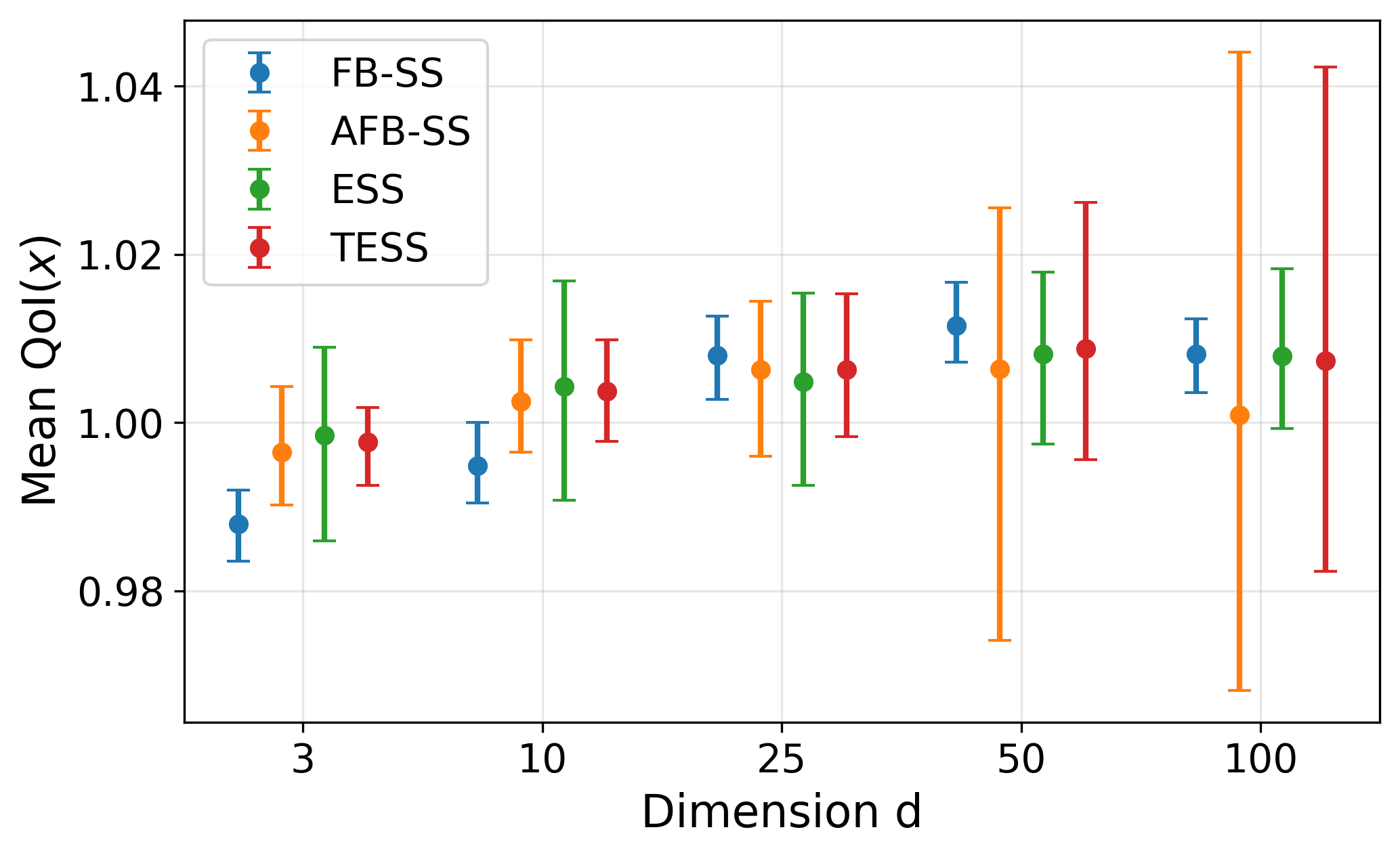}
    \end{minipage}
    \caption{Sampling efficiency and accuracy in the BVP example for the quantity of interest $f$ over the dimension $d$.
    Left: Effective sample size per chain, shown as mean $\pm$ one standard deviation over $100$ chains.
    Right: Posterior mean estimates of $f$. Points show the mean of the $100$ chain means, and bars range from their empirical $2.5\%$ to $97.5\%$ quantiles.}
    \label{fig:bvp_scaling_qoi_2}
\end{figure}

Figure~\ref{fig:bvp_scaling_qoi_2} shows the resulting sampling efficiency~\eqref{eq:neff} and the estimated posterior means of $f$.
Overall, FB-SS mixes almost independently of the dimension with an effective sample size of about $9\,500$ for all $d\geq3$.
However, for smaller dimensions we can detect again a visible bias which becomes negligible in higher dimensions. 
AFB-SS corrects for the bias but at the cost of a diminishing efficiency for increasing $d$ which is in line with the decreasing acceptance probability. 
ESS is nearly dimension-independent with a lower effective sample size of about $1\,800$ to $2\,300$.
TESS is highly efficient in low dimensions, but its effective sample size falls from about $8\,300$ to $150$ and lies below that of ESS for $d\geq 35$.
Surprisingly its efficiency coincides with AFB-SS in high dimensions.
This indicates that both transport-based samplers suffer from problems to accurately learn the high-dimensional transport maps. 
In summary, FB-SS combines high efficiency with a bias that seems to become negligible in higher dimensions.

\section{Conclusions}
\label{sec:conclusion}

We proposed flow-based slice sampling (FB-SS), which replaces the on-slice Markov kernels of hybrid slice samplers by a learned conditional transport of the prior to the slice distributions, so that each transition requires only a single likelihood evaluation.
We bounded the bias caused by an inexactly learned transport and introduced an adjusted variant based on Metropolisation on the slice.
In our numerical experiments, FB-SS mixed very well and almost independently of the dimension, but its estimates were, in general, biased. 
The adjusted version showed no bias, but its efficiency decreased significantly with the dimension.
Particularly in the high-dimensional example, FB-SS seemed to outperform the benchmark algorithms ESS and TESS (since its bias was not detectable anymore). 
However, the accuracy of the learned flow (and hence, the bias of FB-SS) is tied to the SNIS-based training with the prior as proposal.
This may become inefficient when the posterior concentrates relative to the prior. Moreover, our bias bound requires a uniform control over all slice levels, whereas training only controls an average error.
Improvements on this are left for future work.

\bibliographystyle{splncs04}
\bibliography{references}

\end{document}

%% file: macros.tex
\newcommand{\ode}{(ODE) }
\newcommand{\mc}{\mathcal}

\newcommand{\bbN}{{\mathbb N}}
\newcommand{\bbR}{{\mathbb R}}
\newcommand{\bbZ}{{\mathbb Z}}
\newcommand{\bbC}{{\mathbb C}}
\newcommand{\bbT}{{\mathbb T}}
\newcommand{\bbP}{{\mathbb P}}

\newcommand{\prob}{{\mathbb P}}
\newcommand{\compl}[1]{{#1}^{\mathsf{c}}}
\newcommand{\A}{{\cal A}}
\newcommand{\Bor}{{\cal B}}
\newcommand{\di}{{\mathrm d}}
\newcommand{\e}{\mathrm{e}}
\newcommand{\ii}{\mathrm{i}}
\newcommand{\ev}[1]{\mathbb{E}\!\left[#1\right]}
\newcommand{\evm}[2]{\mathbb{E}_{#1}\!\left[#2\right]}
\newcommand{\Var}[1]{{\mathbb V}\!\left[#1\right]}
\newcommand{\Varm}[2]{\mathbb{V}_{#1}\!\left[#2\right]}
\newcommand{\Std}[1]{{\mathbb S}{\bf td}\!\left[#1\right]}
\newcommand{\Varkoef}[1]{{\bf V}_{#1}}
\newcommand{\Cov}[2]{{\mathbb C}{\bf ov}\!\left[#1,#2\right]}
\newcommand{\Cova}[1]{{\mathbb C}{\bf ov}\!\left[#1\right]}
\newcommand{\Cor}[2]{{\mathbb C}{\bf orr}\!\left[#1,#2\right]}
\newcommand{\Corr}[1]{{\mathbb C}{\bf orr}\left[#1\right]}

\newcommand{\F}{{\cal F}}
\newcommand{\ZR}{{\mathbb X}}
\newcommand{\Zyl}{{\cal Z}}
\newcommand{\Zyla}{{\cal Z}(\T,\ZR,\A_\ZR)}
\newcommand{\AXT}{{\cal A}_\ZR^{\T}}
\newcommand{\AXTI}{{\cal A}_\ZR^{\T_1}}
\newcommand{\card}[1]{{\mathrm card}(#1)}
\newcommand{\Lp}{{\mathrm L}}
\newcommand{\Zerl}{{\mathfrak Z}}
\newcommand{\Zerlm}{{\mathring{\mathfrak Z}}}
\newcommand{\cE}{{\cal E}}
\newcommand{\1}{{\mathbf 1}}
\newcommand{\HiW}{{\cal H}_W}
\newcommand{\spn}{{\mathrm span}}
\newcommand{\Real}[1]{{\mathrm Re}\!\left[#1\right]}
\newcommand{\Cont}{{\mathrm C}}
\newcommand{\diag}{{\mathrm diag}}
\newcommand{\ident}{\mathrm I}

\newcommand{\Bin}{{\mathrm Bin}}
\newcommand{\Hyp}{{\mathrm Hyp}}
\newcommand{\Poisson}{{\mathrm Poi}}
\newcommand{\Geom}{{\mathrm Geo}}
\newcommand{\Nv}{{\mathrm N}}
\newcommand{\Fv}{{\mathrm F}}
\newcommand{\tv}{{\mathrm t}}
\newcommand{\LNv}{{\mathrm LN}}
\newcommand{\U}{{\mathrm U}}
\newcommand{\Uv}{{\mathrm U}}
\newcommand{\Exp}{{\mathrm Exp}}
\newcommand{\Gam}{{\mathrm Gam}}

\newcommand{\M}{{\mathbb M}}

\newcommand{\vek}[1]{{\mathbf{#1}}}
\newcommand{\bs}{\boldsymbol}
\renewcommand{\d}{\, \mathrm d}

\newcommand{\eps}{\epsilon}
\newcommand{\veps}{\varepsilon}
\newcommand{\argmin}{\operatornamewithlimits{argmin}}
\newcommand{\argmax}{\operatornamewithlimits{argmax}}

\newcommand{\MSE}{{\mathrm MSE}}

\newcommand{\R}{\mathcal R}
\newcommand{\mcP}{\mathcal P}
\newcommand{\RD}{\mathcal R_{\mu}}
\newcommand{\RS}{\mathcal R_{S}}
\newcommand{\Rs}{\mathcal R_{s}}

\newcommand{\D}{{\mathcal D}}
\newcommand{\X}{\mathcal X}
\newcommand{\Y}{\mathcal Y}

\renewcommand{\H}{{\mathcal H}}
\renewcommand{\F}{{\mathcal F}}
\newcommand{\W}{\mathcal W}

\newcommand{\ERM}{\mathrm{ERM}}
\newcommand{\SRM}{\mathrm{SRM}}
\newcommand{\SVM}{\mathrm{SVM}}
\newcommand{\MBL}{\mathrm{MBL}}
\newcommand{\VC}{\mathrm{VCD}}
\newcommand{\ND}{\mathrm{ND}}
\newcommand{\PD}{\mathrm{PD}}
\newcommand{\fat}{\mathrm{fat}}
\newcommand{\N}{\mathcal N}
\newcommand{\rg}{\mathrm{rg}\,}
\newcommand{\sgn}{\mathrm{sgn}}
\newcommand{\sig}{\mathrm{sig}}
\newcommand{\id}{\mathrm{id}\,}
\newcommand{\LF}{\mathrm{L}}

\newcommand{\restr}[2]{#1\!\mid_{#2}}

\newcommand{\prior}{\pi_0}
\newcommand{\post}{\pi}
\newcommand{\priorp}{\pi_0}
\newcommand{\postp}{\pi}
\newcommand{\postApp}{\tilde \pi}
\newcommand{\likeli}{\rho}
\newcommand{\peps}{p_\veps}
\newcommand{\join}{\check{\pi}}
\newcommand{\joinApp}{\tilde{\eta}}

\renewcommand{\dh}{d.\,h. }
\newcommand{\zB}{z.\,B. }
\newcommand{\vale}{[0,1]}
\newcommand{\val}[2]{[#1,#2]}
\newcommand{\valof}{[0,\infty)}
\newcommand{\supnorm}[1]{\lVert #1 \rVert_\infty}
\newcommand{\Lip}{\mathrm{Lip}}

\newcommand{\slice}{\post_{0,u}}
\newcommand{\sliceApp}{\tilde\pi_{0,u}}
\newcommand{\piss}{P_\text{I}}
\newcommand{\pfb}{P_\text{FB}}
\newcommand{\pafb}{P_\text{AFB}}
\newcommand{\Kess}{K_{\text{ESS}}}

\renewcommand{\t}{t}
\newcommand{\latent}{\mu_{\mathrm{lat}}}
\newcommand{\data}{\mu_{\mathrm{data}}}
\newcommand{\dataApp}{\tilde{\mu}_{\mathrm{data}}}
\newcommand{\mut}{\mu_\t}
\newcommand{\start}{\mu_0}
\newcommand{\ziel}{\mu_1}
\newcommand{\zielApp}{\tilde{\mu}_1}
\newcommand{\flow}{\Phi}
\newcommand{\CFM}{\mathrm{CFM}}
\newcommand{\CFMApp}{\tilde{\mathrm{CFM}}}
\newcommand{\tX}{\tilde{X}}
\newcommand{\tmu}{\widetilde \mu}
\newcommand{\flowF}{(\flow_\t)_{\t \in \vale}}
\newcommand{\FM}{\mathrm{FM}}
\newcommand{\BFM}{\mathrm{BFM}}
\newcommand{\RBFM}{\mathrm{RBFM}}
\newcommand{\gemV}{\check{\mu}}

\newcommand{\mcL}{\mc L}
\newcommand{\E}{\mathrm E}